\pdfoutput=1
\documentclass[12pt]{article}
\usepackage[utf8]{inputenc}
\usepackage[british]{babel}
\usepackage{cmap}
\usepackage{lmodern}
\usepackage[T1]{fontenc}

\usepackage{amssymb, amsmath, amsthm}
\usepackage[a4paper,top=25mm,bottom=25mm,left=25mm,right=25mm]{geometry}
\usepackage{ragged2e}

\usepackage[dvipsnames,svgnames,table]{xcolor}
\definecolor{lightgreen}{rgb}{0.85, 0.95, 0.85}

\usepackage{authblk}
\usepackage{pifont}
\usepackage{graphicx}
\usepackage{placeins}
\usepackage[figuresright]{rotating}
\usepackage{multirow}
\usepackage{footnote}
\usepackage[stable]{footmisc}
\usepackage{pdflscape}
\usepackage[nottoc,notlot,notlof]{tocbibind}

\usepackage{array}
\newcolumntype{K}[1]{>{\centering\arraybackslash$}p{#1}<{$}}

\makesavenoteenv{tabular}
\usepackage{tabularx}
\usepackage{booktabs}
\usepackage{threeparttable}
\usepackage[referable]{threeparttablex}
\newcolumntype{R}{>{\raggedleft\arraybackslash}X}
\newcolumntype{L}{>{\raggedright\arraybackslash}X}
\newcolumntype{C}{>{\centering\arraybackslash}X}

\usepackage[semicolon]{natbib}
\usepackage[hyphens]{xurl}
\usepackage[nopatch=footnote]{microtype}
\usepackage[justification=centering]{caption}
\usepackage[labelformat=simple]{subcaption}
\usepackage{hyperref}
\hypersetup{
  colorlinks   = true,
  urlcolor     = blue,
  linkcolor    = blue,
  citecolor    = ForestGreen
}

\makeatletter
\let\@fnsymbol\@alph
\makeatother

\def\keywords{\vspace{.5em}
{\noindent \textit{Keywords}: }}

\title{Offensive--Defensive Elo Ratings for Tactical Analytics in International Football}

\author{
\href{https://orcid.org/0000-0003-0417-8108}{C\'esar Renn\'o-Costa}\thanks{~E-mail: \emph{cesar@imd.ufrn.br} \newline
Universidade Federal do Rio Grande do Norte, Instituto Metr\'opole Digital, Natal-RN, Brazil}
}

\date{\today}

\begin{document}
\maketitle

\thispagestyle{empty}

\begin{abstract}
\noindent
Standard Elo ratings summarize a football team with a single number, which works well for leaderboards and seeding but hides how teams play. Two equally rated sides can look very different on the pitch, one relying on attacking volume and the other on defensive organization. This paper introduces a two-dimensional offensive--defensive Elo model (\textsf{2EloOD}) that updates attacking output and defensive solidity separately through closed-form goal-residual exchanges across 49,520 international matches from 1872 to 2026. Normalizing both dimensions against contemporary elite peers places squads from different decades on the same tactical scale. Applied to 76 years of modern international football, the model tests the widely discussed 1982 World Cup turning point: Italy's victory over Brazil in Barcelona marked the start of a 28-year defensive shift across both World Cup champions and the World Top-20 before elite play returned to its pre-1982 balance after 2011. At the same time, the data separate Brazil's sharp absolute defensive tightening after 1982 from its later peer-relative defensive shift. The framework also maps multi-decade national identities, tracks tactical changes inside single federations, and quantifies the underdog effect in Paraguay's 2026 World Cup upset over Germany and across 4,035 competitive underdog matches.

\keywords{sports analytics; Elo rating; offensive and defensive modeling; tactical evolution; 1982 World Cup; underdog strategy}
\end{abstract}

\clearpage
\restoregeometry

\section{Introduction} \label{Sec1}

Scalar rating systems such as the official FIFA World Ranking \citep{FIFA2018c} and World Football Elo Ratings (\url{eloratings.net}) \citep{LasekSzlavikBhulai2013, GasquezRoyuela2016} dominate international football governance because one number immediately supports public leaderboards, tournament seeding pots, confederation slot allocations, and evaluations of competition formats \citep{Csato2021a, Renno-Costa2023, CsatoKissSzadoczki2025, DevriesereCsatoGoossens2025, Renno-Costa2026}. Compressing a team into a single scalar, however, discards how it plays. Two national teams of equal overall strength can rely on opposite styles: one may pair a strong attack with an open defense in high-scoring games, whereas another relies on compact defense and wins low-scoring matches by narrow margins. A single rating treats both sides as identical, so it cannot tell whether elite football has become more defensive over time, separate tactical shifts inside the same federation, or measure how contrasting styles affect underdog upsets.

Separating team strength into attacking and defensive components is well established in static and dynamic bivariate Poisson and state-space models \citep{Maher1982, DixonColes1997, KarlisNtzoufras2003, LeyvandeWieleVanEeetvelde2019, GorgiKoopmanLit2023}. Dynamic state-space approaches estimate time-varying attack and defense paths by maximum likelihood, Kalman filtering, or sequential Monte Carlo, which suits dense domestic leagues but requires global iterative re-estimation across the whole match network. Recursive Elo updates work differently: updating two zero-sum ratings after each fixture runs in $O(1)$ time per match, keeps every adjustment traceable to realized scorelines, and remains stable across 154 years of sparse cross-confederation fixtures where teams from different continents meet rarely \citep{GerkenZhangGarnicaCaparrosGardewegMemmertWunderlich2026}.

This paper presents a two-dimensional offensive--defensive Elo model (\textsf{2EloOD}) designed for historical and tactical analysis of international football. The model updates separate attacking and defensive ratings through zero-sum goal-residual exchanges, combining competition-tier weights, capped goal-margin scaling, and causal annual home-advantage updates. Normalizing both dimensions against contemporary elite peers places squads from 1950 to 2026 on a common inflation-free scale, while pairing the ratings with a bivariate Dixon--Coles scoreline model allows matchup probability and counterfactual calculations. Using this framework, the paper examines how FIFA World Cup champions shifted across tactical eras, tests the 1982 turning point following Italy's win over Brazil across both global elite football and Brazil's own trajectory, traces long-term national profiles and generational changes among World Cup winners, and measures how tactical orientation affects underdogs in modern knockout upsets and competitive fixtures.

\section{Methodology} \label{Sec2}

This section defines the historical match dataset, the two-dimensional offensive--defensive Elo model, its coupling to bivariate Dixon--Coles scoreline probabilities for matchup analysis, and the cross-era normalization used to compare squads across seven decades.

\subsection{Historical Match Dataset} \label{Sec21}

This analysis uses the public international men's football archive of 49,520 matches played between 30 November 1872 and 19 July 2026 \citep{Jurisoo2026}. Each record provides the match date, competing national teams, full-time goals scored $(g_A, g_B)$, neutral-venue indicator, and tournament category spanning international friendlies, minor and regional tournaments, FIFA World Cup and continental qualifiers, continental championship finals, and FIFA World Cup final tournaments. Every team's offensive and defensive ratings are initialized uniformly at $1{,}500$ points in 1872 and propagated chronologically match-by-match so that pre-match ratings at any date depend strictly on earlier fixtures. All tactical and historical analyses focus on the post-1949 modern era ($1950\text{--}2026$, $N = 46{,}182$ matches), covering all 20 FIFA World Cup editions since the resumption of international competition after the Second World War.

\subsection{Two-Dimensional Goal-Residual Elo Model} \label{Sec22}

Instead of assigning each team a single overall strength, the \textsf{2EloOD} model represents national team $i$ at match time $t$ by a two-dimensional state vector $\mathbf{R}_i^{(t)} = [R_{\text{Off}, i}^{(t)}, \, R_{\text{Def}, i}^{(t)}]^\top$, where $R_{\text{Off}, i}^{(t)}$ measures attacking goal-generation capacity and $R_{\text{Def}, i}^{(t)}$ measures defensive goal-prevention solidity. Higher values in both components denote stronger performance (higher attacking output and stronger defensive resistance).

For a match between home team $A$ and away team $B$, expected goal scoring rates $\hat{\mu}_A$ and $\hat{\mu}_B$ depend on the asymmetric matchup between each side's attack and its opponent's defense, scaled relative to the historical international baseline $\mu_{\text{base}} = 1.35$ goals per team:
\begin{align}
\hat{\mu}_A &= \mu_{\text{base}} \cdot 10^{\left( R_{\text{Off}, A}^{(t)} - R_{\text{Def}, B}^{(t)} + h_m \right) / D_{\text{OD}}}, \label{eq:2elood_mu_home} \\
\hat{\mu}_B &= \mu_{\text{base}} \cdot 10^{\left( R_{\text{Off}, B}^{(t)} - R_{\text{Def}, A}^{(t)} - h_m \right) / D_{\text{OD}}}, \label{eq:2elood_mu_away}
\end{align}
where $D_{\text{OD}}$ is the goal-expectation scale divisor and $h_m = H_y^{\text{OD}}$ for non-neutral fixtures ($h_m = 0$ on neutral ground). To keep extreme mismatches numerically stable, exponents are bounded to $[-3, 3]$ and expected goal rates to $[0.01, 15.0]$. Home advantage enters symmetrically by raising the home team's expected scoring rate and lowering the away team's expected scoring rate by the same offset $h_m$.

After observing the realized scoreline $(g_A, g_B)$, offensive and defensive ratings are updated via two independent zero-sum goal-residual exchanges pairing home attack with away defense and away attack with home defense:
\begin{align}
R_{\text{Off}, A}^{(t+1)} &= R_{\text{Off}, A}^{(t)} + K_{\text{eff}}^{(m)} \cdot \left( g_A - \hat{\mu}_A \right), \qquad R_{\text{Def}, B}^{(t+1)} = R_{\text{Def}, B}^{(t)} + K_{\text{eff}}^{(m)} \cdot \left( \hat{\mu}_A - g_A \right), \label{eq:2elood_update_1} \\
R_{\text{Off}, B}^{(t+1)} &= R_{\text{Off}, B}^{(t)} + K_{\text{eff}}^{(m)} \cdot \left( g_B - \hat{\mu}_B \right), \qquad R_{\text{Def}, A}^{(t+1)} = R_{\text{Def}, A}^{(t)} + K_{\text{eff}}^{(m)} \cdot \left( \hat{\mu}_B - g_B \right). \label{eq:2elood_update_2}
\end{align}
Because $\Delta R_{\text{Off}, A} + \Delta R_{\text{Def}, B} = 0$ and $\Delta R_{\text{Off}, B} + \Delta R_{\text{Def}, A} = 0$, the sum of all offensive and defensive ratings across the international match network is strictly conserved after every fixture, preventing unbounded rating inflation over 154 years. Whenever team $A$ scores more goals than expected against team $B$'s defense ($g_A > \hat{\mu}_A$), team $A$'s offensive rating rises by the exact amount that team $B$'s defensive rating falls.

The effective update step $K_{\text{eff}}^{(m)} = K_{\text{tier}} \cdot G(N_{\text{eff}})$ combines a monotonic competition-tier weight $K_{\text{tier}} \in \{K_{\text{friendly}}, K_{\text{minor}}, K_{\text{qual}}, K_{\text{major}}, K_{\text{WC}}\}$ with a non-linear goal-margin multiplier $G(N_{\text{eff}})$:
\begin{equation}
G(N_{\text{eff}}) = \begin{cases}
1, & \text{if } N_{\text{eff}} \le 1; \\
G_2, & \text{if } N_{\text{eff}} = 2; \\
a_{\text{margin}} + b_{\text{margin}} \cdot N_{\text{eff}}, & \text{if } N_{\text{eff}} \ge 3;
\end{cases}
\label{eq:margin_mult}
\end{equation}
where $N_{\text{eff}} = \min(\lvert g_A - g_B \rvert, C)$ caps the effective margin at $C = 3$ goals. Because the residual $(g - \hat{\mu})$ in Eqs.~\eqref{eq:2elood_update_1}--\eqref{eq:2elood_update_2} already scales linearly with goals scored, capping $G$ at three goals retains sensitivity to scoreline residuals while preventing quadratic distortion from extreme blowouts in mismatched qualifiers.

To account for the historical evolution of home-field advantage in international football without look-ahead bias or sensitivity to intra-day fixture ordering, $H_y^{\text{OD}}$ adapts once at the end of each calendar year $y$. When home advantage is properly calibrated, home teams should accrue zero net rating change on average across non-neutral fixtures; accordingly, $H_y^{\text{OD}}$ updates from the annual mean net offensive and defensive rating transfer of home teams across the set $\mathcal{M}_y^{\text{home}}$ of non-neutral matches played in year $y$:
\begin{align}
H_{y+1}^{\text{OD}} &= \max\left( 0, \; H_y^{\text{OD}} + K_H^{\text{OD}} \cdot \Phi_y^{\text{OD, mean}} \right), \label{eq:2elood_home_adapt} \\
\Phi_y^{\text{OD, mean}} &= \frac{1}{2 \lvert \mathcal{M}_y^{\text{home}} \rvert} \sum_{m \in \mathcal{M}_y^{\text{home}}} \left( \Delta R_{\text{Off}, h, m} + \Delta R_{\text{Def}, h, m} \right), \label{eq:2elood_home_phi}
\end{align}
initialized at $H_0^{\text{OD}} = 100$ points in 1872. Normalizing by the annual match count $\lvert \mathcal{M}_y^{\text{home}} \rvert$ keeps the feedback step scale-invariant even as annual international match volume expanded more than tenfold from the 1950s to the 2020s. The complete parameter values used throughout the study are listed in the left panel of Table~\ref{tab:2elood_params}.

\begin{table*}[t]
\centering
\caption{\textbf{Model specification listing \textsf{2EloOD} rating parameters alongside fitted bivariate Dixon--Coles scoreline coefficients.} Left panel reports the rating parameters governing Eqs.~\eqref{eq:2elood_mu_home}--\eqref{eq:2elood_home_phi} (with fixed $H_0^{\text{OD}} = 100$, $\mu_{\text{base}} = 1.35$, and margin cap $C = 3$); right panel lists the maximum-likelihood bivariate Dixon--Coles regression coefficients governing Eqs.~\eqref{eq:dc_home}--\eqref{eq:bivariate_dc}.}
\label{tab:2elood_params}
\resizebox{\textwidth}{!}{%
\begin{tabular}{lc c l cc}
\toprule
\multicolumn{2}{c}{\textbf{\textsf{2EloOD} Rating Parameters}} & & \multicolumn{3}{c}{\textbf{Bivariate Dixon--Coles Coefficients}} \\
\cmidrule(lr){1-2} \cmidrule(lr){4-6}
\textbf{Parameter} & \textbf{Value} & & \textbf{Regression Term} & Home ($\lambda$) & Away ($\mu$) \\
\midrule
$K_{\text{friendly}}$ / $K_{\text{minor}}$ & 24.48 / 24.49 & & Intercept ($\beta_0$) & $+0.5044$ & $-0.0095$ \\
$K_{\text{qual}}$ / $K_{\text{major}}$ & 24.49 / 29.54 & & $\tilde{\Delta r}_{\text{off}}$ ($\beta_{\text{off}}$) & $+0.4326$ & $-0.0965$ \\
$K_{\text{WC}}$ & 35.32 & & $\tilde{\Delta r}_{\text{def}}$ ($\beta_{\text{def}}$) & $-0.0859$ & $+0.4573$ \\
$H_0^{\text{OD}}$ (1872) / $K_H^{\text{OD}}$ & 100.00 / 4.00 & & Neutral ($N_m$, $\beta_{\text{neutral}}$) & $-0.1418$ & $+0.2696$ \\
$D_{\text{OD}}$ / $\mu_{\text{base}}$ & 1703.20 / 1.35 & & Dixon--Coles $\rho$ & \multicolumn{2}{c}{$-0.0413$} \\
$G_2$ / $a_{\text{margin}}$ / $b_{\text{margin}}$ / $C$ & 1.283 / 0.644 / 0.177 / 3 & & Total Regression Params & \multicolumn{2}{c}{9 (4 Home + 4 Away + $\rho$)} \\
\bottomrule
\end{tabular}%
}
\end{table*}

\subsection{Bivariate Dixon--Coles Scoreline Model} \label{Sec23}

To translate two-dimensional offensive and defensive ratings into neutral-venue win probabilities, expected match scoring volume, and tactical matchup counterfactuals (Sections~\ref{Sec33} and~\ref{Sec35}), I pair \textsf{2EloOD} with a log-linear bivariate Dixon--Coles Poisson regression \citep{DixonColes1997}. Each fixture supplies two standardized asymmetric matchup differentials:
\begin{equation}
\tilde{\Delta r}_{\text{off}, m} = \frac{R_{\text{Off}, A}^{(t)} - R_{\text{Def}, B}^{(t)}}{400}, \qquad \tilde{\Delta r}_{\text{def}, m} = \frac{R_{\text{Off}, B}^{(t)} - R_{\text{Def}, A}^{(t)}}{400},
\label{eq:2elood_glm_diffs}
\end{equation}
measuring home attacking advantage against away defense and away attacking advantage against home defense, respectively. Expected home ($\lambda_m$) and away ($\mu_m$) scoring intensities follow independent log-linear equations with neutral-venue indicator $N_m \in \{0, 1\}$:
\begin{align}
\ln(\lambda_m) &= \beta_{0,h} + \beta_{\text{off},h} \, \tilde{\Delta r}_{\text{off}, m} + \beta_{\text{def},h} \, \tilde{\Delta r}_{\text{def}, m} + \beta_{\text{neutral},h} \, N_m, \label{eq:dc_home} \\
\ln(\mu_m) &= \beta_{0,a} + \beta_{\text{off},a} \, \tilde{\Delta r}_{\text{off}, m} + \beta_{\text{def},a} \, \tilde{\Delta r}_{\text{def}, m} + \beta_{\text{neutral},a} \, N_m. \label{eq:dc_away}
\end{align}
Joint scoreline probabilities over the truncated $11 \times 11$ goal grid ($x, y \in \{0, \dots, 10\}$) follow the bivariate Dixon--Coles distribution, renormalized to unity:
\begin{equation}
P(Y_A = x, Y_B = y \mid \lambda_m, \mu_m, \rho) = \tau(x, y, \lambda_m, \mu_m, \rho) \, \frac{\lambda_m^x e^{-\lambda_m}}{x!} \, \frac{\mu_m^y e^{-\mu_m}}{y!},
\label{eq:bivariate_dc}
\end{equation}
where $\tau(x, y, \lambda_m, \mu_m, \rho)$ equals $1 - \lambda_m\mu_m\rho$ for $(0,0)$, $1 + \mu_m\rho$ for $(1,0)$, $1 + \lambda_m\rho$ for $(0,1)$, $1 - \rho$ for $(1,1)$, and $1$ otherwise. Estimating all nine coefficients by joint maximum likelihood across modern international matches yields the values in the right panel of Table~\ref{tab:2elood_params}. Expected home scoring responds primarily to home attack versus away defense ($\beta_{\text{off},h} = +0.4326$), while away scoring responds symmetrically to away attack versus home defense ($\beta_{\text{def},a} = +0.4573$). Both cross-channel slopes are small and negative ($\beta_{\text{def},h} = -0.0859$, $\beta_{\text{off},a} = -0.0965$), which reflects a practical tactical trade-off: facing a stronger opposing attack slightly lowers a team's own expected scoring rate, consistent with holding more players back in defense. Although $h_m$ enters Eqs.~\eqref{eq:2elood_mu_home}--\eqref{eq:2elood_mu_away} symmetrically, the separate neutral-venue coefficients ($\beta_{\text{neutral},h} = -0.1418$ versus $\beta_{\text{neutral},a} = +0.2696$) allow the scoreline model to reflect the empirical asymmetry between home attacking boost and away defensive suppression.

\subsection{Cross-Era Tactical Normalization} \label{Sec24}

Although raw \textsf{2EloOD} ratings are zero-sum across all active nations, comparing teams separated by seven decades requires accounting for the expansion of international football from roughly 50 active FIFA members in 1950 to more than 200 in 2026. As the pool of weaker nations grows, the mean rating of elite contenders drifts upward even when their superiority over peer contenders stays constant. To compare historical squads on a common, inflation-free scale, I define the Top-10 Consensus Expected Dominance Index.

At any date $t$, let $\mathcal{A}_t$ denote the set of active national teams that have played at least one international match within the preceding 24 months. Sorting $\{R_{\text{Off}, i}^{(t)} : i \in \mathcal{A}_t\}$ and $\{R_{\text{Def}, i}^{(t)} : i \in \mathcal{A}_t\}$ in descending order, I compute trimmed elite anchors $\bar{R}_{\text{Off}}^{(t)}$ and $\bar{R}_{\text{Def}}^{(t)}$ as the arithmetic mean of ranks 3 through 8 in each dimension, excluding the top two outliers so a single dominant generation does not distort the contemporary reference bar. Team $i$'s normalized offensive and defensive dominance indices on a $0$ to $10$ scale are then defined via the model's own scale divisor $D_{\text{OD}}$:
\begin{equation}
\text{Index}_{\text{Off}, i}^{(t)} = \frac{10}{1 + 10^{\left( \bar{R}_{\text{Off}}^{(t)} - R_{\text{Off}, i}^{(t)} \right) / D_{\text{OD}}}}, \qquad
\text{Index}_{\text{Def}, i}^{(t)} = \frac{10}{1 + 10^{\left( \bar{R}_{\text{Def}}^{(t)} - R_{\text{Def}, i}^{(t)} \right) / D_{\text{OD}}}}.
\label{eq:top10_index}
\end{equation}
A score of $5.0$ represents parity with the contemporary world Top-10 consensus in that phase of play; values above $5.0$ denote elite dominance even among top contenders, while values below $5.0$ denote sub-elite capability. From these two coordinates, I define two summary quantities:
\begin{equation}
Q_i^{(t)} = \frac{1}{2}\left( \text{Index}_{\text{Off}, i}^{(t)} + \text{Index}_{\text{Def}, i}^{(t)} \right), \qquad \Delta_{\text{style}, i}^{(t)} = \text{Index}_{\text{Off}, i}^{(t)} - \text{Index}_{\text{Def}, i}^{(t)}.
\label{eq:style_metrics}
\end{equation}
Here $Q_i^{(t)}$ measures combined overall quality, while the tactical tilt $\Delta_{\text{style}, i}^{(t)}$ measures stylistic balance: positive values denote an attack-tilted identity (offense stronger than defense relative to contemporary peers), negative values denote a defense-tilted identity, and values near zero indicate balanced two-way strength. Plotting teams in the $(\text{Index}_{\text{Def}}, \text{Index}_{\text{Off}})$ plane partitions international football into four quadrants around the $(5.0, 5.0)$ elite baseline: balanced elite teams ($\text{Index}_{\text{Off}} \ge 5, \text{Index}_{\text{Def}} \ge 5$), attack-first teams ($\text{Index}_{\text{Off}} \ge 5, \text{Index}_{\text{Def}} < 5$), defense-first specialists ($\text{Index}_{\text{Off}} < 5, \text{Index}_{\text{Def}} \ge 5$), and developing or sub-baseline sides ($\text{Index}_{\text{Off}} < 5, \text{Index}_{\text{Def}} < 5$).

\section{Tactical Analytics in International Football} \label{Sec3}

\subsection{Elite Identities in Normalized Tactical Space} \label{Sec31}

\begin{figure}[t]
\centering
\includegraphics[width=\textwidth]{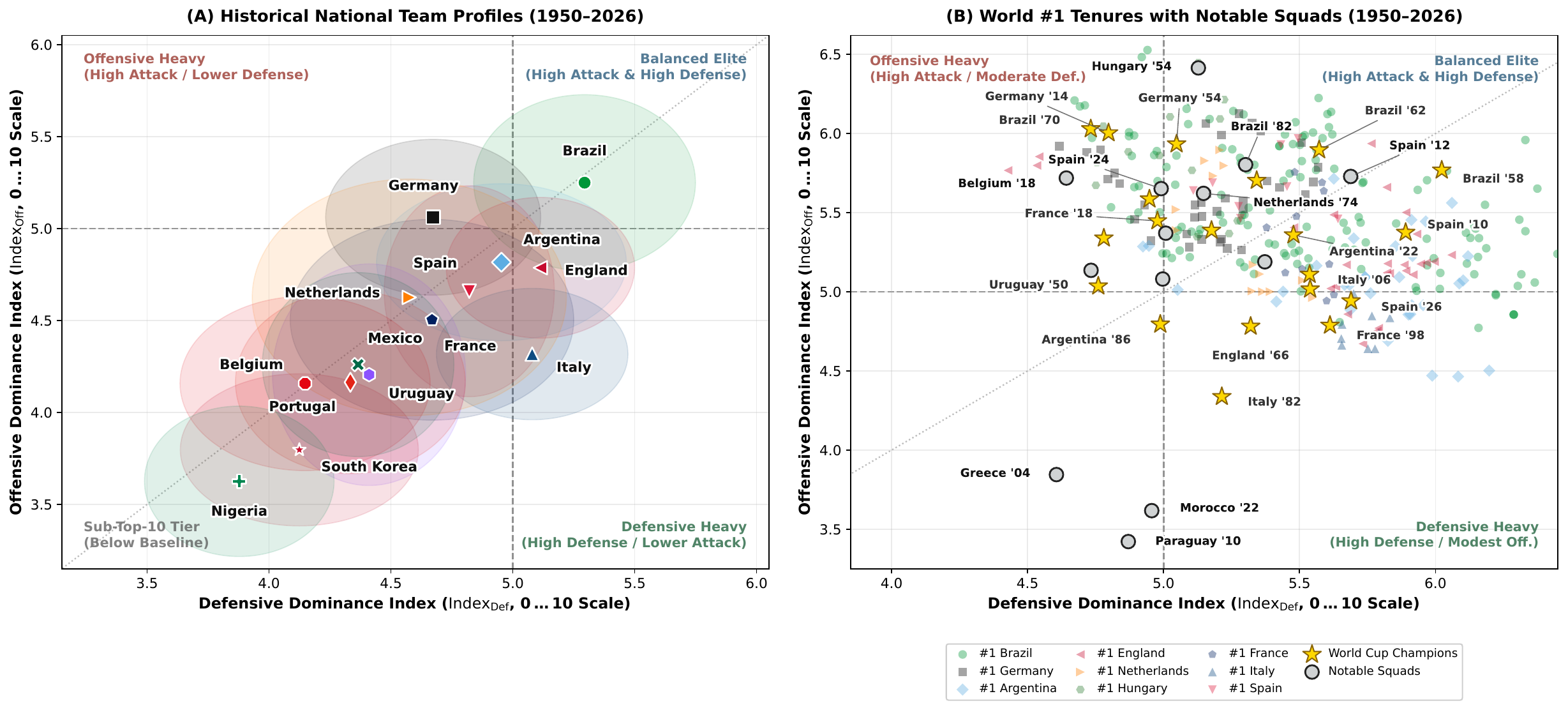}
\caption{\textbf{Normalized tactical style space separates enduring national football identities across 76 years of international competition.} (\textit{A}) 76-year historical average offensive and defensive dominance indices ($\text{Index}_{\text{Def}}$, $\text{Index}_{\text{Off}}$) with $1\sigma$ dispersion ellipses across 14 representative national teams ($1950\text{--}2026$, \textsf{2EloOD}). (\textit{B}) Quarterly snapshots of sustained World \#1 tenures ($\ge 90$ days ranked first in combined strength $Q$, colored by nation), all 20 FIFA World Cup champions (gold stars), and notable non-World-Cup-winning squads (silver circles). Dashed crosshairs mark the $(5.0, 5.0)$ Top-10 consensus baseline and the dotted diagonal indicates equal offensive and defensive balance.}
\label{fig:tactical_style_space}
\end{figure}

Applying the Top-10 Consensus Expected Dominance normalization (Eq.~\eqref{eq:top10_index}) across all active international teams from 1950 to 2026 maps both multi-decade national football cultures and peak tournament squads onto a single inflation-free plane. Figure~\ref{fig:tactical_style_space}(A) plots the 76-year historical mean offensive and defensive dominance indices alongside $1\sigma$ dispersion ellipses for 14 representative nations spanning Europe, South America, North America, Asia, and Africa, evaluated on a uniform 15-day calendar grid ($1{,}864$ snapshots per nation). Clear structural clusters form around the $(5.0, 5.0)$ Top-10 consensus threshold. Brazil is the only nation whose 76-year mean sits strictly inside the Balanced Elite quadrant ($\text{Index}_{\text{Def}} = 5.29$, $\text{Index}_{\text{Off}} = 5.25$, combined strength $Q = 5.27$, mean tilt $-0.04$), reflecting sustained two-way strength across generations. Germany stands alone in the Offensive Heavy quadrant ($\text{Index}_{\text{Off}} = 5.06$, $\text{Index}_{\text{Def}} = 4.67$, mean tilt $+0.39$), whereas Italy ($\text{Index}_{\text{Def}} = 5.08$, $\text{Index}_{\text{Off}} = 4.32$, mean tilt $-0.76$) and England ($\text{Index}_{\text{Def}} = 5.11$, $\text{Index}_{\text{Off}} = 4.79$, mean tilt $-0.33$) anchor the Defensive Heavy quadrant. Argentina ($Q = 4.89$, tilt $-0.14$), Spain ($Q = 4.74$, tilt $-0.16$), the Netherlands ($Q = 4.60$, tilt $+0.05$), and France ($Q = 4.59$, tilt $-0.16$) sit close to the elite boundary, with the Netherlands showing the widest historical dispersion ($\sigma_{\text{Def}} = 0.64$, $\sigma_{\text{Off}} = 0.64$) due to sharp generational cycles. Non-European challengers such as Mexico ($Q = 4.31$), South Korea ($Q = 3.96$), and Nigeria ($Q = 3.75$) occupy lower tiers in the sub-baseline quadrant while displaying measurable defensive tilt ($-0.11$ to $-0.33$).

Figure~\ref{fig:tactical_style_space}(B) shifts from long-term averages to peak international performance, overlaying all 315 quarterly snapshots of sustained World \#1 tenures ($\ge 90$ days ranked first in combined strength $Q$) alongside all 20 FIFA World Cup champions (gold stars) and 13 notable non-World-Cup-winning squads (silver circles). Brazil accounts for 146 of the 315 quarterly World \#1 snapshots ($46.3\%$), followed by Germany (37), Argentina (31), England (27), the Netherlands (15), Hungary (14), France (10), Italy (9), and Spain (9). Even at comparable overall strength, World \#1 spells and notable tournament squads occupy very different parts of the plane. Hungary's 1954 finalists still hold the highest offensive dominance in the 76-year record ($\text{Index}_{\text{Off}} = 6.41$, $\text{Index}_{\text{Def}} = 5.13$, tilt $+1.29$), while the Netherlands 1974 ($\text{Index}_{\text{Off}} = 5.62$, tilt $+0.47$), Brazil 1982 ($\text{Index}_{\text{Off}} = 5.80$, tilt $+0.50$), Belgium 2018 ($\text{Index}_{\text{Off}} = 5.72$, tilt $+1.08$), and Spain 2024 ($\text{Index}_{\text{Off}} = 5.65$, tilt $+0.66$) mark offensive peaks above the balance diagonal. Spain's Euro 2012 squad sat almost directly on the balance line ($\text{Index}_{\text{Def}} = 5.69$, $\text{Index}_{\text{Off}} = 5.73$, $Q = 5.71$), whereas underdog runs such as Greece 2004 ($\text{Index}_{\text{Def}} = 4.61$, tilt $-0.76$), Paraguay 2010 ($\text{Index}_{\text{Def}} = 4.87$, tilt $-1.45$), and Morocco 2022 ($\text{Index}_{\text{Def}} = 4.96$, tilt $-1.34$) sit in the lower defensive region well below the offensive baseline.

\subsection{Global Tactical Evolution of FIFA World Cup Champions} \label{Sec32}

\begin{figure}[t]
\centering
\includegraphics[width=\textwidth]{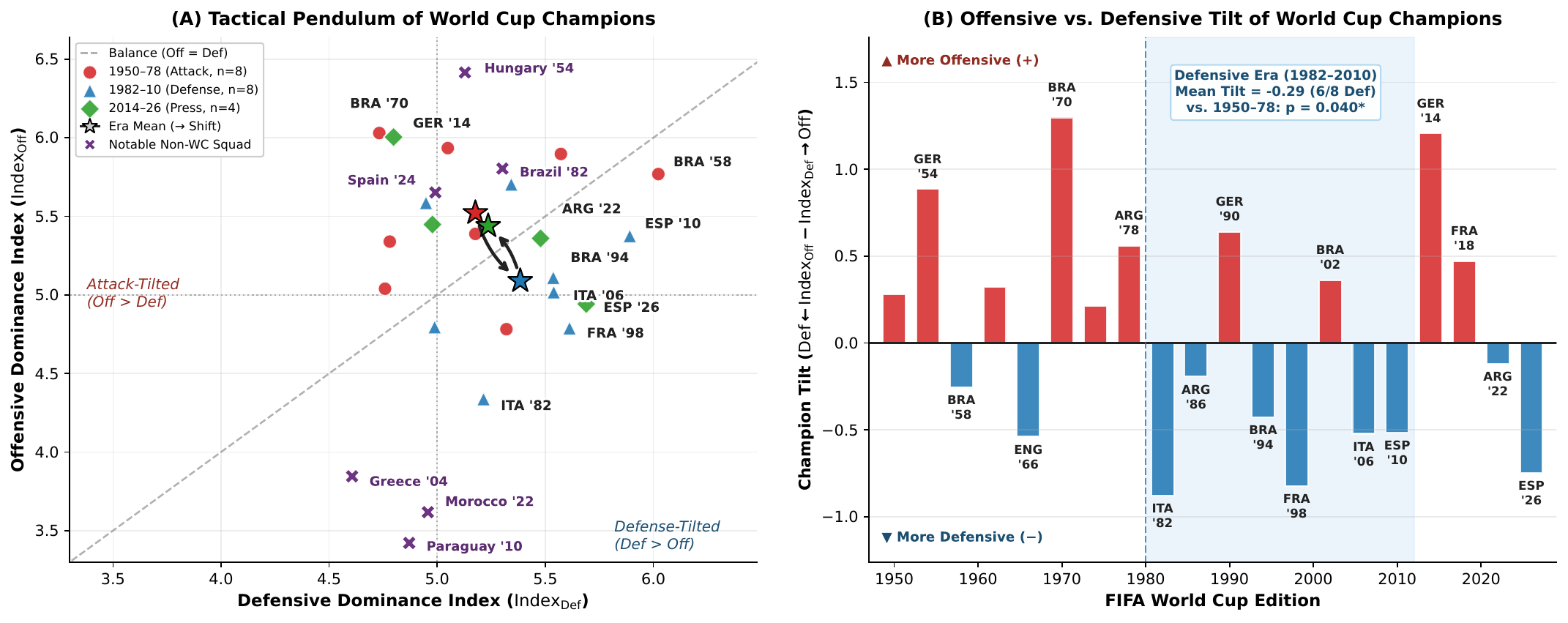}
\caption{\textbf{FIFA World Cup champions swung from an attacking regime in 1950--1978 to a defensive control era in 1982--2010 before rebounding from 2014 onward.} (\textit{A}) Post-final offensive and defensive dominance indices for all 20 World Cup champions grouped into three historical eras (colored markers), era centroids (stars connected by arrows tracing the era shifts), and notable non-World-Cup-winning squads including Brazil 1982 (purple crosses). (\textit{B}) Per-edition tactical tilt ($\text{Index}_{\text{Off}} - \text{Index}_{\text{Def}}$, positive values indicating more offensive play and negative values indicating more defensive play) across 1950--2026, highlighting the 1982--2010 defensive control era initiated by Italy's 1982 triumph (shaded blue, Welch $p = 0.040$ vs.\ 1950--1978).}
\label{fig:champions_evolution}
\end{figure}

Tracking all 20 FIFA World Cup champions from 1950 to 2026 in this normalized style space shows how successful playing styles changed across eras. Table~\ref{tab:wc_champions_eras} and Figure~\ref{fig:champions_evolution} summarize champion offensive dominance, defensive dominance, tactical tilt ($\Delta_{\text{style}} = \text{Index}_{\text{Off}} - \text{Index}_{\text{Def}}$), and pre-tournament global ranks across three tactical periods.

\begin{table*}[t]
\centering
\caption{\textbf{FIFA World Cup champions shifted significantly toward defensive control from 1982 through 2010 before rebounding toward attacking play.} Mean post-final offensive dominance ($\text{Index}_{\text{Off}}$), defensive dominance ($\text{Index}_{\text{Def}}$), tactical tilt ($\Delta_{\text{style}} = \text{Index}_{\text{Off}} - \text{Index}_{\text{Def}}$), combined strength $Q$, and pre-tournament world offensive and defensive ranks among active nations across all 20 editions ($1950\text{--}2026$).}
\label{tab:wc_champions_eras}
\resizebox{\textwidth}{!}{%
\begin{tabular}{l c cccc cc l}
\toprule
\textbf{Historical Era} & \textbf{Editions} & \textbf{$\text{Index}_{\text{Off}}$} & \textbf{$\text{Index}_{\text{Def}}$} & \textbf{Tilt ($\Delta_{\text{style}}$)} & \textbf{Strength ($Q$)} & \textbf{Pre-WC Off} & \textbf{Pre-WC Def} & \textbf{Representative Champions} \\
\midrule
1950--1978 (Attacking Era) & 8 & 5.52 & 5.18 & $+0.35$ & 5.35 & \#6.0 & \#10.0 & Brazil '70 ($+1.30$), Germany '54 ($+0.89$), Argentina '78 ($+0.56$) \\
1982--2010 (Defensive Control) & 8 & 5.09 & 5.38 & $-0.29$ & 5.24 & \#13.0 & \#5.6 & Italy '82 ($-0.88$), France '98 ($-0.82$), Italy '06 ($-0.52$), Spain '10 ($-0.52$) \\
2014--2026 (Modern High-Press) & 4 & 5.44 & 5.24 & $+0.20$ & 5.34 & \#3.2 & \#10.5 & Germany '14 ($+1.21$), France '18 ($+0.47$), Spain '26 ($-0.75$) \\
\midrule
\textbf{All 20 Champions (1950--2026)} & \textbf{20} & \textbf{5.33} & \textbf{5.27} & \textbf{$+0.06$} & \textbf{5.30} & \textbf{\#8.2} & \textbf{\#8.3} & \textbf{10 Attack-Tilted / 10 Defense-Tilted (Era 1 vs.\ 2: $p = 0.040^{*}$)} \\
All 20 Runners-Up (1950--2026) & 20 & 5.11 & 5.02 & $+0.09$ & 5.06 & \textit{n/a} & \textit{n/a} & Paired $t$-test vs.\ Winners: Def $p = 0.047^{*}$, Off $p = 0.200$ \\
\bottomrule
\end{tabular}%
}
\end{table*}

World Cup winners did not drift steadily toward a single style; instead, the era centroids in Figure~\ref{fig:champions_evolution}(A) and the per-edition tilt bars in Figure~\ref{fig:champions_evolution}(B) show a swing across three periods. Between 1950 and 1978, six of the eight World Cup champions were attack-tilted (mean $\text{Index}_{\text{Off}} = 5.52$ vs.\ $\text{Index}_{\text{Def}} = 5.18$, mean tilt $+0.35$, entering the tournament ranked on average 6.0th in offense versus 10.0th in defense), led by West Germany 1954 ($+0.89$), Brazil 1970 ($\text{Index}_{\text{Off}} = 6.03$, $\text{Index}_{\text{Def}} = 4.73$, tilt $+1.30$), West Germany 1974 ($+0.21$), and Argentina 1978 ($+0.56$), alongside Hungary's 1954 finalists.

From 1982 onward, championship profiles flipped sharply. Across the eight World Cup editions from 1982 through 2010, six of the eight champions were defense-tilted, averaging $\text{Index}_{\text{Def}} = 5.38$ against $\text{Index}_{\text{Off}} = 5.09$ (mean tilt $-0.29$, with pre-tournament defensive rank averaging 5.6th versus 13.0th in offense). That shift from the 1950--1978 attacking era ($+0.35$) to the 1982--2010 defensive control era ($-0.29$) is statistically significant (two-sided Welch $t = 2.27$, $p = 0.040$). Alongside Italy 1982 ($\text{Index}_{\text{Off}} = 4.34$, $\text{Index}_{\text{Def}} = 5.21$, tilt $-0.88$), this period includes Argentina 1986 ($-0.19$), Brazil's pragmatic 1994 squad ($-0.43$), France 1998 ($\text{Index}_{\text{Def}} = 5.61$, tilt $-0.82$), Italy 2006 ($\text{Index}_{\text{Def}} = 5.54$, tilt $-0.52$), and Spain 2010 ($\text{Index}_{\text{Def}} = 5.89$, tilt $-0.52$), interrupted only by attacking wins for West Germany 1990 ($+0.64$) and Brazil 2002 ($+0.36$). Since 2014, champions moved back toward aggressive, high-pressing attack (mean $\text{Index}_{\text{Off}} = 5.44$, mean pre-tournament offensive rank 3.2nd), led by Germany 2014 ($\text{Index}_{\text{Off}} = 6.00$, tilt $+1.21$) and France 2018 ($+0.47$), followed by balanced Argentina 2022 ($\text{Index}_{\text{Off}} = 5.36$, $\text{Index}_{\text{Def}} = 5.48$) and Spain's defensively resolute 2026 World Cup title ($\text{Index}_{\text{Def}} = 5.69$, tilt $-0.75$).

A direct paired comparison between all 20 World Cup champions and their beaten finalists quantifies the old coaching adage that defense wins finals. Across 1950--2026, winners and runners-up do not differ significantly in offensive dominance ($5.33$ vs.\ $5.11$, paired $t$-test $p = 0.200$), whereas champions outperform runners-up in defensive dominance ($5.27$ vs.\ $5.02$, paired $t$-test $p = 0.047$). Every major European Championship underdog title over the past four decades also relied on a defensive tilt, including Denmark 1992 ($\text{Index}_{\text{Off}} = 4.60$, $\text{Index}_{\text{Def}} = 4.93$, tilt $-0.33$), Greece 2004 ($\text{Index}_{\text{Off}} = 3.85$, $\text{Index}_{\text{Def}} = 4.61$, tilt $-0.76$), Portugal 2016 ($-0.49$), and Italy 2021 ($-0.47$). Because 20 World Cup titles form a small sample, the next section examines the 1982 shift directly through the Italy--Brazil match, the wider World Top-20 field, and Brazil's own post-1982 record.

\subsection{The 1982 Sarri\`a Turning Point} \label{Sec33}

\begin{figure}[p]
\centering
\includegraphics[width=\textwidth]{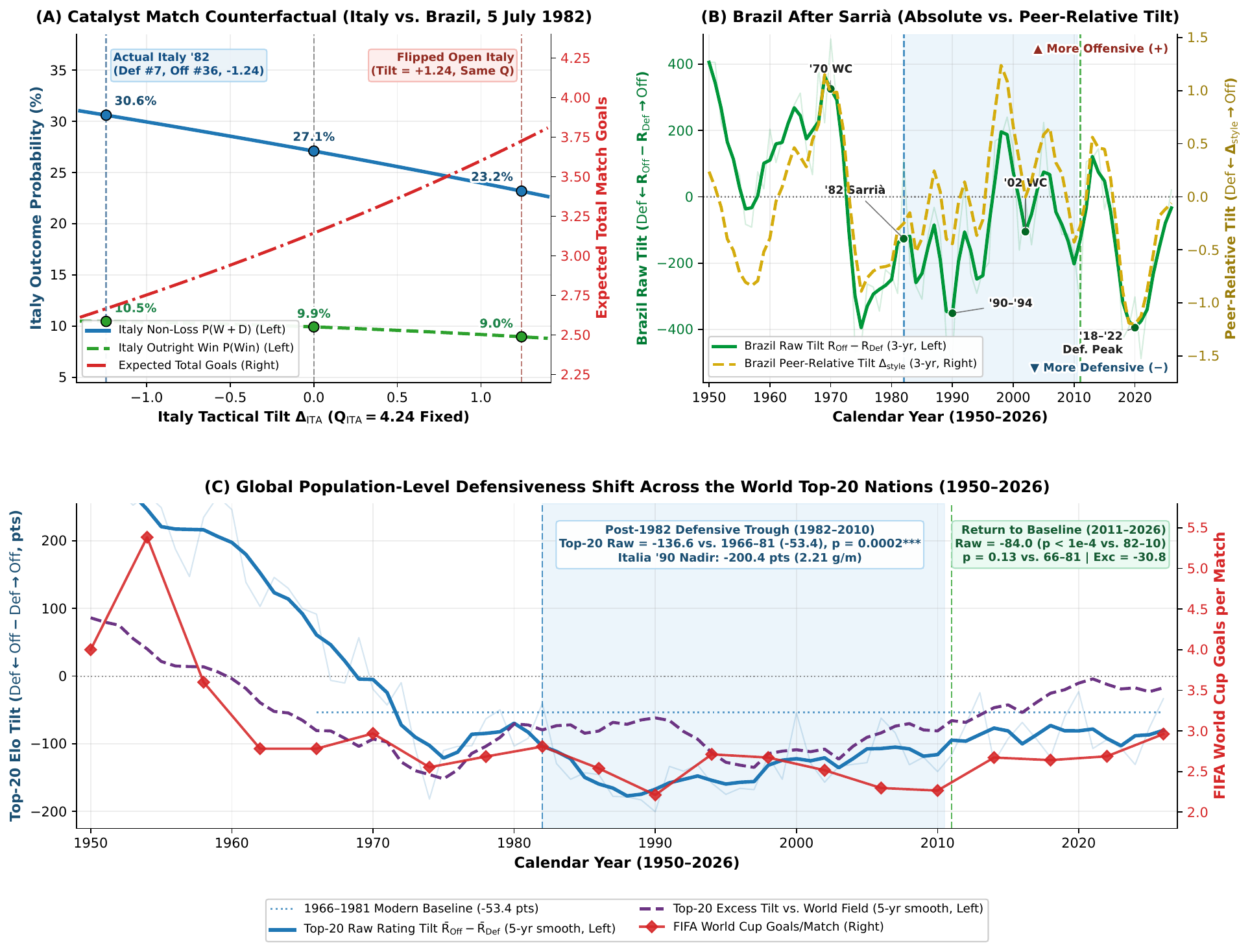}
\caption{\textbf{The 1982 Sarri\`a upset triggered a measurable 28-year global defensive shift while splitting Brazil's absolute tightening from its peer-relative standing.} (\textit{A}) Pre-match bivariate Dixon--Coles counterfactual for Italy versus Brazil on 5 July 1982 holding Italy's combined strength fixed ($Q_{\text{ITA}} = 4.24$), showing how Italy's extreme defensive asymmetry ($\Delta_{\text{ITA}} = -1.24$) raised both non-loss ($23.2\%$ to $30.6\%$) and outright win ($9.0\%$ to $10.5\%$) probabilities while compressing expected total match goals ($3.73$ to $2.67$). (\textit{B}) Brazil's 3-year smoothed raw Elo tilt ($R_{\text{Off}} - R_{\text{Def}}$, solid green, left axis) contrasted with its peer-relative normalized tilt ($\Delta_{\text{style}}$, dashed gold, right axis) across 1950--2026, with positive values indicating more offensive play and negative values indicating more defensive play. (\textit{C}) Population-level test across all World Top-20 national teams tracking five-year smoothed raw rating tilt ($\bar{R}_{\text{Off}} - \bar{R}_{\text{Def}}$, solid blue), excess tilt relative to the world field (dashed purple), and FIFA World Cup goals per match (red diamonds, right axis), confirming a deep post-1982 defensive trough ($p = 2.4 \times 10^{-4}$ vs.\ 1966--1981) followed by a return to the pre-1982 modern equilibrium after 2011--2014.}
\label{fig:1982_theory}
\end{figure}

The 5 July 1982 second-round World Cup match between Italy and Brazil at Estadi de Sarri\`a in Barcelona, remembered in Brazil as the \textit{Trag\'edia do Sarri\`a}, is widely treated by football historians and former players as a turning point after which pragmatic defensive organization overtook open attacking play \citep{Wilson2018}. Using \textsf{2EloOD}, this hypothesis can be tested directly at three levels: the pre-match tactical asymmetry at Sarri\`a, the long-run trajectory of the World Top-20 from 1950 to 2026, and Brazil's own record after 1982 (Figure~\ref{fig:1982_theory}).

Pre-match \textsf{2EloOD} ratings show how stark the stylistic contrast was at Sarri\`a. Entering the group decider, Tel\^e Santana's Brazil stood atop world football ($R_{\text{Off}} = 2{,}408.4$, ranked 1st in the world; $R_{\text{Def}} = 2{,}387.9$, ranked 2nd; $Q_{\text{BRA}} = 5.66$, attack-tilted at $\Delta_{\text{BRA}} = +0.24$). Enzo Bearzot's Italy entered as a clear underdog ($Q_{\text{ITA}} = 4.24$) with an extreme defensive skew: ranked 7th in the world defensively ($R_{\text{Def}} = 2{,}185.3$, $\text{Index}_{\text{Def}} = 4.86$) yet only 36th offensively ($R_{\text{Off}} = 1{,}755.8$, $\text{Index}_{\text{Off}} = 3.62$, tilt $\Delta_{\text{ITA}} = -1.24$). Figure~\ref{fig:1982_theory}(A) and Table~\ref{tab:1982_sarria_counterfactual} hold Italy's combined strength fixed at $Q_{\text{ITA}} = 4.24$ while varying its tactical tilt from its actual defensive profile ($\Delta_{\text{ITA}} = -1.24$) through balanced ($\Delta_{\text{ITA}} = 0.00$) to an equally strong attacking counterfactual ($\Delta_{\text{ITA}} = +1.24$). Because Brazil needed only a draw to reach the semifinals whereas Italy required a win, the counterfactual evaluates both survival and outright win chances. Italy's defensive build lowered expected match scoring by more than a full goal ($3.73$ down to $2.67$ total goals, pulling Brazil down from $2.83$ to $2.02$ expected goals), lifting Italy's non-loss probability by $32.0\%$ relative ($23.19\%$ to $30.61\%$) and its outright win probability by $16.7\%$ relative ($8.96\%$ to $10.46\%$, or $+20.0\%$ relative when holding Italy's raw mean rating constant). Although the match unfolded as a $3\text{--}2$ counter-attacking win, the pre-match scoreline surface confirms that Italy's defensive organization gave it the widest upset margin against the tournament's leading attack.

\begin{table*}[t]
\centering
\caption{\textbf{Italy's pre-match defensive specialization at Sarri\`a raised both non-loss and outright win probabilities while compressing expected match scoring by more than a full goal.} Bivariate Dixon--Coles projections for Italy ($Q_{\text{ITA}} = 4.24$) against Brazil ($Q_{\text{BRA}} = 5.66$, $\Delta_{\text{BRA}} = +0.24$) on 5 July 1982, holding Italy's combined quality fixed across three tactical orientations.}
\label{tab:1982_sarria_counterfactual}
\resizebox{\textwidth}{!}{%
\begin{tabular}{l ccccc c}
\toprule
\textbf{Italy Tactical Profile ($Q_{\text{ITA}} = 4.24$ Fixed)} & \textbf{$P(\text{Win})$} & \textbf{$P(\text{Draw})$} & \textbf{$P(\text{Non-Loss})$} & \textbf{Exp.\ Total Goals} & \textbf{Exp.\ Brazil Goals} & \textbf{Gain vs.\ Open} \\
\midrule
\textbf{Actual Defensive Italy ($\Delta_{\text{ITA}} = -1.24$)} & \textbf{10.46\%} & \textbf{20.15\%} & \textbf{30.61\%} & \textbf{2.67} & \textbf{2.02} & \textbf{$1.32\times$ Non-Loss ($+16.7\%$ Win)} \\
Counterfactual Balanced Italy ($\Delta_{\text{ITA}} = 0.00$) & 9.92\% & 17.18\% & 27.10\% & 3.14 & 2.38 & $1.17\times$ Non-Loss ($+10.7\%$ Win) \\
Flipped Attacking Italy ($\Delta_{\text{ITA}} = +1.24$) & 8.96\% & 14.23\% & 23.19\% & 3.73 & 2.83 & \textit{ref.} \\
\bottomrule
\end{tabular}%
}
\end{table*}

Next, I test whether elite international football as a whole shifted toward defensive play after 1982 and when that shift reversed. Interpreting raw rating trajectories requires care because expected scoring in Eqs.~\eqref{eq:2elood_mu_home}--\eqref{eq:2elood_mu_away} is anchored to the fixed historical baseline $\mu_{\text{base}} = 1.35$ goals per team. Whenever global scoring rates fall below $\mu_{\text{base}}$, negative goal residuals mechanically transfer zero-sum rating mass from $R_{\text{Off}}$ to $R_{\text{Def}}$ across the network; as a result, the raw Top-20 mean tilt ($\bar{R}_{\text{Off}} - \bar{R}_{\text{Def}}$) combines tactical changes with secular shifts in average international goals per match. To separate peer-relative style from global scoring drift, I pair the inflation-free Top-10 Expected Dominance Index ($\Delta_{\text{style}}$ in Section~\ref{Sec32}) with the Top-20 excess tilt relative to the global field, $(\bar{R}_{\text{Off}}^{\text{Top-20}} - \bar{R}_{\text{Off}}^{\text{All}}) - (\bar{R}_{\text{Def}}^{\text{Top-20}} - \bar{R}_{\text{Def}}^{\text{All}})$ in Figure~\ref{fig:1982_theory}(C). Because global scoring shifts move the Top-20 and the full field together, excess tilt cancels that baseline drift and isolates whether top nations pull ahead of the field mainly through defense or through attack.

Figure~\ref{fig:1982_theory}(C) shows both the drop in scoring and the peer-relative defensive shift over time. Following the high-scoring post-war era of 1950--1965 (Top-20 raw tilt $+211.3$ points, only $18.8\%$ of Top-20 sides defense-tilted), elite football settled into a modern pre-1982 baseline during 1966--1981 (Top-20 raw tilt $-53.4$ points, Top-10 raw tilt $-48.1$ points, $61.2\%$ defense-tilted, Top-32 competitive scoring $2.52$ goals per match). After 1982, even compared with this 1966--1981 baseline, top teams became markedly more defensive: across 1982--2010, Top-20 raw tilt dropped to $-136.6$ points (two-sided Welch $t = 4.45$, $p = 2.4 \times 10^{-4}$ vs.\ 1966--1981; $p = 4.0 \times 10^{-9}$ vs.\ 1950--1981), Top-10 raw tilt fell to $-140.6$ points ($p = 0.0011$, and $-161.6$ during 1982--1993, $p = 2.4 \times 10^{-4}$), and Top-20 excess tilt relative to the world field stood at $-91.4$ points ($75.3\%$ of Top-20 nations defense-tilted). The series hit its lowest point at the 1990 FIFA World Cup in Italy, where single-year Top-20 raw tilt reached $-200.4$ points (Top-10 raw tilt $-239.7$ points), competitive Top-32 matches fell to $2.11$ goals per game, and World Cup finals averaged a record-low $2.21$ goals per match.

The same series shows when the post-1982 defensive phase ended. Although FIFA's 1992 back-pass ban and 1994 three-points-for-a-win rule halted the 1986--1990 scoring decline, top teams stayed heavily defense-tilted relative to the rest of the world throughout 1994--2010 (Top-20 raw tilt $-129.8$ points, Top-20 excess tilt vs.\ the world field $-106.7$ points, with the 2006 and 2010 World Cups dropping back to $2.30$ and $2.27$ goals per match). A sustained recovery began in 2011--2014, when the five-year rolling Top-20 raw tilt climbed back above $-100$ points (2011) and the five-year rolling excess tilt rose back above $-50$ points (2014). Across 2011--2026, Top-20 raw tilt rebounded from $-136.6$ to $-84.0$ points (Welch $t = -4.68$, $p = 4.7 \times 10^{-5}$ vs.\ 1982--2010), Top-10 raw tilt rose from $-140.6$ to $-63.4$ points ($p = 1.4 \times 10^{-4}$), Top-20 excess tilt relative to the world field recovered from $-91.4$ to $-30.8$ points ($p = 5.9 \times 10^{-6}$, reaching $-7.6$ during 2020--2026), and FIFA World Cup finals scoring increased from $2.50$ to $2.77$ goals per match ($p = 0.034$, reaching $2.96$ in 2026). Comparing 2011--2026 against the modern pre-1982 baseline of 1966--1981 shows no statistically significant difference in either Top-10 ($p = 0.562$) or Top-20 ($p = 0.128$) raw tilt. Together, the normalized champion indices ($\Delta_{\text{style}}$) and global-field excess tilt indicate that elite international football returned to its 1966--1981 balance after 2011--2014 without reverting to the high-scoring post-war period before 1966.

The \textsf{2EloOD} record also allows testing how players from Brazil's 1982 squad remembered the aftermath of Sarri\`a. Reflecting on the loss to Italy in his biography, captain S\'ocrates wrote that ``the defeat of that team, in the fateful match in Barcelona against Italy (who went on to become world champions), was a heavy blow to the Brazilian style of play that our side represented so well. From that moment on, greater emphasis than ever before was placed on results-driven football, because the football business was growing enormously and financial resources always chase winners, even when they offer spectacles of poorer quality. Brazilian football, from that point onward, would never be the same'' \citep{Downie2017}. In documentary reflections on the same match, Zico similarly argued that ``Brazilian football paid a very high price for that defeat. From 1982 onward, physical strength, marking, and playing for a single goal began to be prioritized, leaving aside the creativity and talent that had always been our hallmark'' \citep{SantiagoTendler2014, Salles2026}.

Brazil's own \textsf{2EloOD} trajectory in Figure~\ref{fig:1982_theory}(B) separates absolute defensive performance from peer-relative standing. In absolute terms, the numbers match S\'ocrates and Zico's account: across competitive fixtures, Brazil's goals conceded fell from $0.99$ per match during 1950--1982 ($N = 190$) to $0.75$ during 1983--2010 ($N = 224$, Welch $t = 2.49$, $p = 0.013$), clean sheets climbed from $42.1\%$ to $50.4\%$ (and in World Cup finals from $40.8\%$ to $52.5\%$, with goals conceded dropping from $0.94$ to $0.65$), scoring eased from $2.34$ to $2.01$ goals per match ($p = 0.067$), and Brazil's raw competitive \textsf{2EloOD} tilt ($R_{\text{Off}} - R_{\text{Def}}$) swung from $+4.2$ to $-55.9$ points ($p = 0.0037$). Immediately after Sarri\`a, Brazil's normalized World Cup profile also turned defensive, moving from $+0.43$ in 1982 to $-0.07$ in 1986, $-0.67$ in 1990, and $-0.43$ when winning the 1994 World Cup ($\text{Index}_{\text{Def}} = 5.54$). Measured relative to contemporary Top-10 peers over the full 1983--2010 span, however, Brazil remained slightly more attack-tilted than the elite average (mean normalized tilt $+0.18$ vs.\ $-0.12$ in 1950--1982, $p = 0.040$, lifted by attacking sides in 1998 at $+0.41$, 2002 at $+0.55$, and 2006 at $+0.74$), because rival elite nations moved even further toward defensive containment. Brazil's deepest peer-relative defensive shift occurred later, during 2011--2026 ($\text{Index}_{\text{Def}} = 5.65$, $p = 0.0016$ vs.\ 1983--2010; mean normalized tilt $-0.29$, $p = 0.016$; raw competitive tilt $-163.6$ points, reaching $-0.73$ in 2018 and $-1.20$ in 2022), right when the rest of top-tier international football was shifting back toward attack.

\subsection{Longitudinal Trajectories of World Cup Champion Nations} \label{Sec34}

\begin{figure}[p]
\centering
\includegraphics[width=0.92\textwidth]{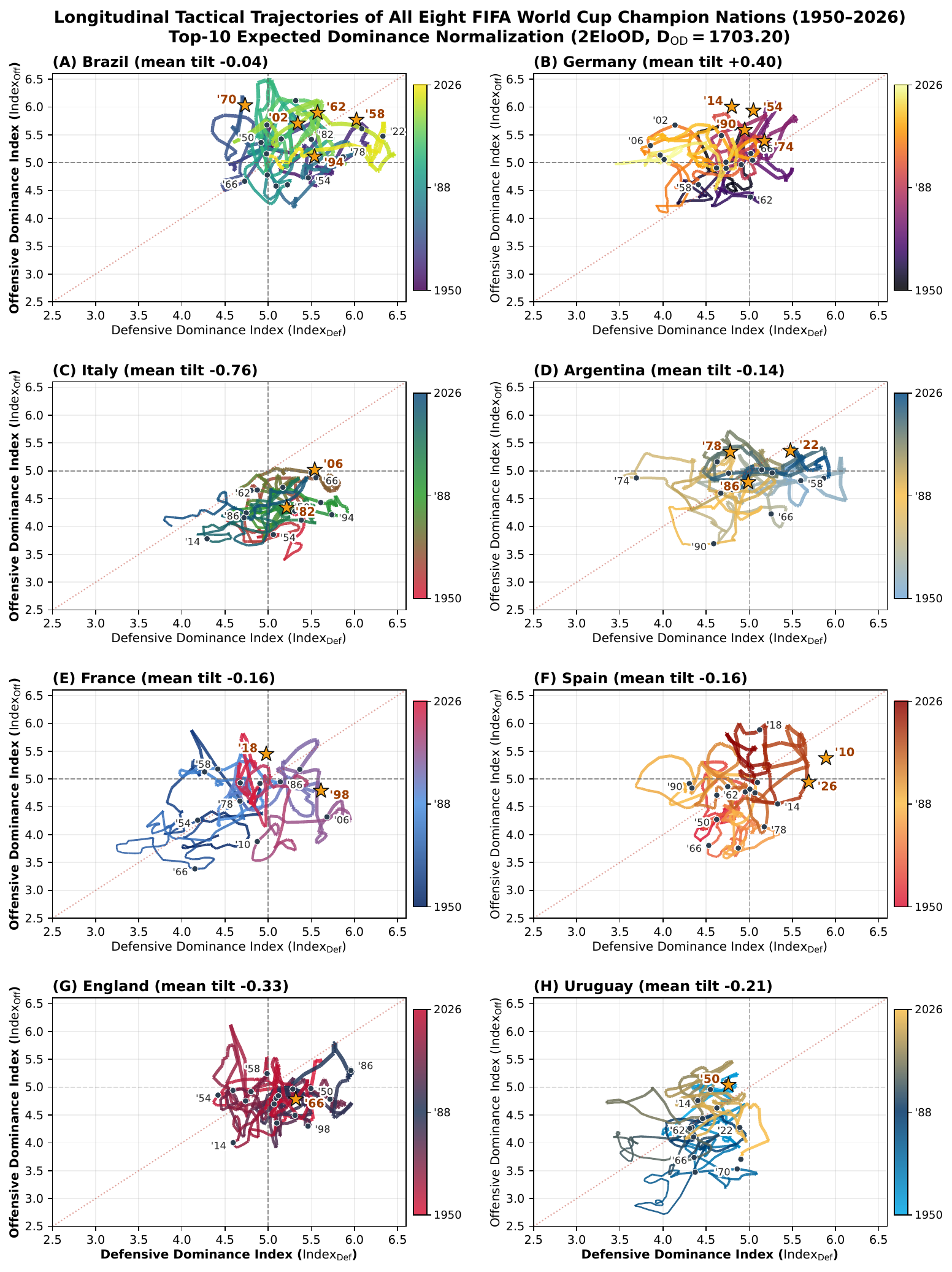}
\caption{\textbf{All eight FIFA World Cup champion nations trace distinct multi-decade tactical signatures across normalized offensive--defensive space.} Each panel tracks a nation's six-month smoothed path in $(\text{Index}_{\text{Def}}, \text{Index}_{\text{Off}})$ space from 1950 to 2026 under \textsf{2EloOD}, using national-identity color gradients to encode calendar time and linewidth to encode combined strength $Q$. Dark circles denote World Cup participations, gold stars mark World Cup championships, dashed crosshairs denote the $(5.0, 5.0)$ Top-10 consensus baseline, and dotted diagonals indicate equal offensive and defensive balance.}
\label{fig:8champions_trajectories}
\end{figure}

Tracking teams continuously in the $(\text{Index}_{\text{Def}}, \text{Index}_{\text{Off}})$ plane shows whether national football cultures persist across generations or change style across eras. Figure~\ref{fig:8champions_trajectories} plots the 76-year smoothed trajectories ($1950\text{--}2026$, 45-day resampled with six-month rolling smoothing and dynamic linewidth proportional to combined strength $Q$) for all eight FIFA World Cup champion nations, marking every World Cup participation with dark circles and every World Cup title with gold stars.

The eight panels show distinct long-term styles that scalar ratings hide. Germany displays the strongest sustained attacking identity of any major football nation (76-year mean tilt $+0.40$), spending almost its entire post-war history above the balance diagonal and winning all four World Cup titles (1954, 1974, 1990, and 2014) in the attack-tilted half-plane. Italy sits at the opposite end (mean tilt $-0.76$), whose path stays almost exclusively in the defense-tilted region across seven decades, reflecting decades of Italian defensive organization from the \textit{catenaccio} era through its 1982 and 2006 World Cup titles. England (mean tilt $-0.33$) and Uruguay (mean tilt $-0.21$) also lean defensive over the full 76-year span, whereas Brazil (mean tilt $-0.04$), Argentina ($-0.14$), France ($-0.16$), and Spain ($-0.16$) cross both sides of the balance diagonal depending on generational talent and coaching philosophy.

\begin{figure}[t]
\centering
\includegraphics[width=0.96\textwidth]{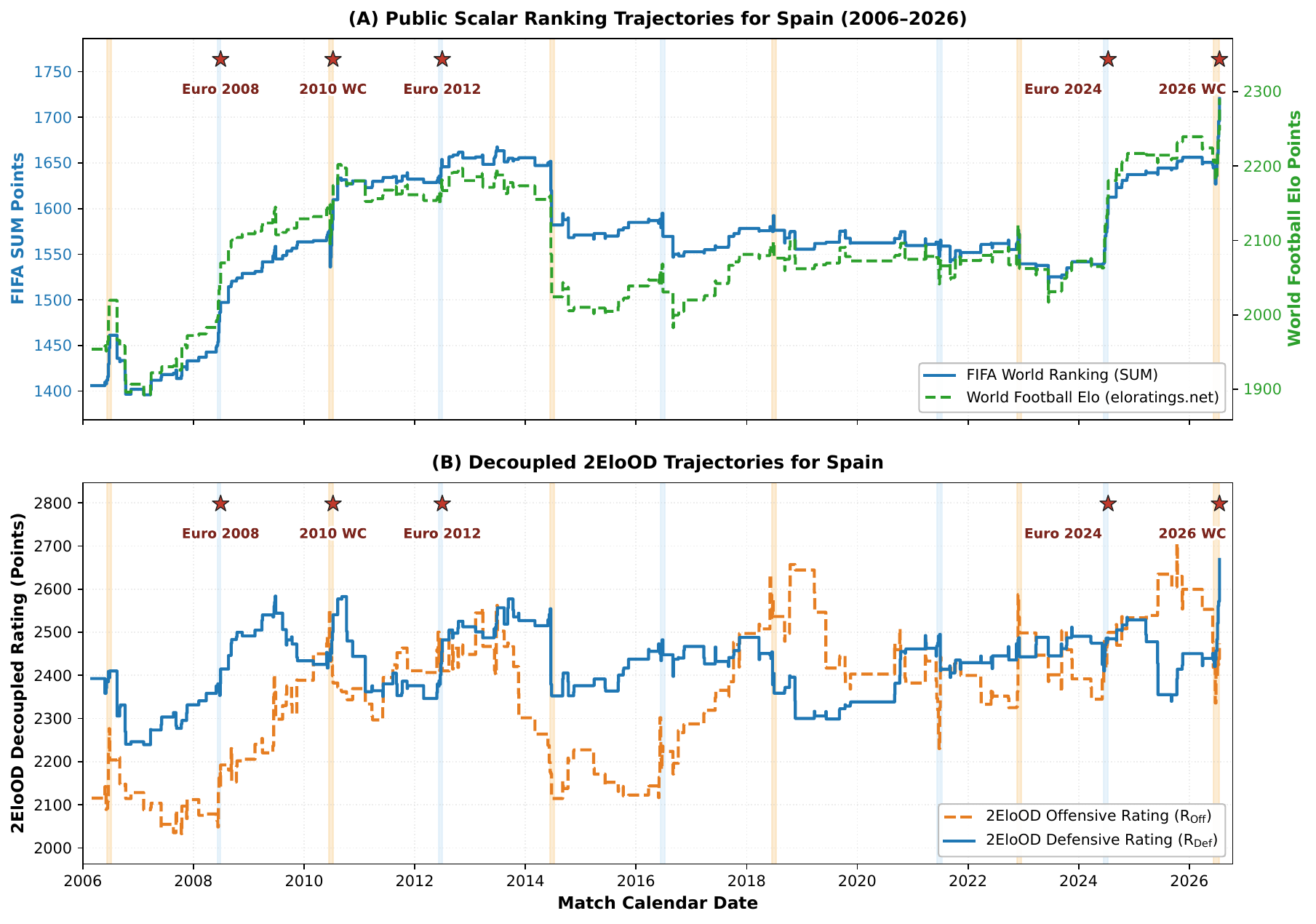}
\caption{\textbf{Decoupled \textsf{2EloOD} ratings distinguish the tactical profiles behind Spain's similar scalar peaks from 2006 to 2026.} (\textit{A}) Public scalar rankings plotted across two aligned vertical axes: official \textsf{FIFA SUM} (blue solid, left axis) and World Football Elo from \texttt{eloratings.net} (green dashed, right axis). (\textit{B}) Decoupled \textsf{2EloOD} offensive rating ($R_{\text{Off}}$, orange dashed) and defensive rating ($R_{\text{Def}}$, blue solid). Shaded vertical bands denote FIFA World Cups (gold) and UEFA European Championships (light blue), with starred markers marking Spain's five major titles.}
\label{fig:spain_case_study}
\end{figure}

To see how decoupled ratings track tactical changes within a single federation over time, Figure~\ref{fig:spain_case_study} compares Spain's 2006--2026 public scalar rankings (\textsf{FIFA SUM} and \texttt{eloratings.net}) with its decoupled \textsf{2EloOD} offensive and defensive ratings. In Panel~(A), both public scalar systems follow closely aligned paths that make Spain's 2008--2012 treble and its 2024--2026 resurgence look like two similar peaks. Panel~(B) shows that those two peaks rested on very different foundations. During Spain's Euro 2008 and 2010 World Cup breakthrough, its defensive rating ran well ahead of its offensive rating (climbing past $2{,}580$ points, $\text{Index}_{\text{Def}} = 5.89$ at the 2010 World Cup, conceding only two goals in seven matches) before reaching balanced two-way strength at Euro 2012 ($\text{Index}_{\text{Off}} = 5.73$, $\text{Index}_{\text{Def}} = 5.69$). After a decade-long rebuild in which offense briefly rose around 2018 while defense dipped, Spain's Euro 2024 title came on the back of a sharp offensive surge driven by vertical wing play ($R_{\text{Off}}$ rising above $2{,}520$ points, $\text{Index}_{\text{Off}} = 5.65$ vs.\ $\text{Index}_{\text{Def}} = 4.99$, tilt $+0.66$), before settling into a more defensive unit at the 2026 World Cup ($R_{\text{Def}} = 2{,}669$, $\text{Index}_{\text{Def}} = 5.69$, tilt $-0.75$, defeating Argentina $1\text{--}0$ in the final). Comparable intra-federation shifts appear in Figure~\ref{fig:8champions_trajectories} for France (moving from a $-0.82$ defensive tilt in 1998 to a $+0.47$ attacking tilt in 2018) and Brazil (shifting from $+1.30$ attacking dominance in 1970 to disciplined defensive balance at $-0.43$ in 1994).

\subsection{Underdog Tactical Strategy} \label{Sec35}

A practical question in tournament preparation is how an underdog facing a stronger opponent should balance attacking ambition against defensive solidity. Because pairing \textsf{2EloOD} with the bivariate Dixon--Coles model (Section~\ref{Sec23}) separates overall strength ($Q$) from tactical tilt ($\Delta_{\text{style}}$), I evaluate underdog strategy on the fitted scoreline surface, examine Paraguay's 2026 World Cup knockout upset over Germany, and check the pattern across 4,035 historical competitive matches.

\begin{figure}[p]
\centering
\includegraphics[width=0.96\textwidth]{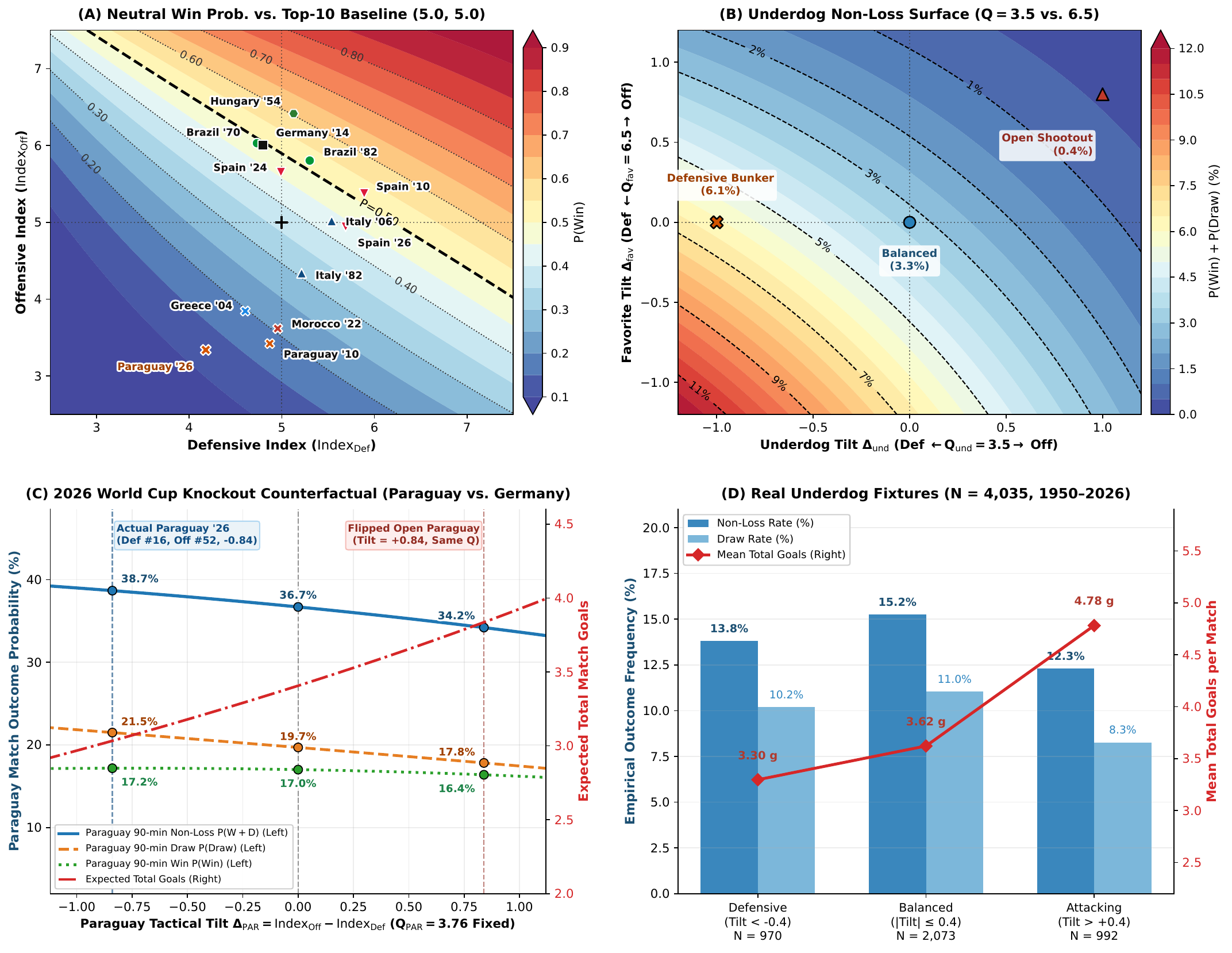}
\caption{\textbf{Defensive specialization raises underdog survival probabilities by compressing expected match goal volume.} (\textit{A}) Neutral-venue win probability $P(\text{Win})$ against a Top-10 consensus opponent $(5.0, 5.0)$ under fitted \textsf{2EloOD} bivariate Dixon--Coles probabilities, overlaid with 13 historical squads including Paraguay 2026. (\textit{B}) General underdog non-loss probability $P(\text{Win}) + P(\text{Draw})$ for a heavy underdog ($Q_{\text{und}} = 3.5$) facing an elite favorite ($Q_{\text{fav}} = 6.5$) across underdog tilt $\Delta_{\text{und}}$ and favorite tilt $\Delta_{\text{fav}}$, marking three canonical tactical archetypes. (\textit{C}) Counterfactual analysis of the 29 June 2026 FIFA World Cup Round of 32 match between Paraguay ($Q_{\text{PAR}} = 3.76$, pre-match tilt $-0.84$) and Germany ($Q_{\text{GER}} = 4.65$, tilt $+1.44$), showing how Paraguay's defensive specialization raised its 90-minute draw ($17.8\%$ to $21.5\%$) and non-loss ($34.2\%$ to $38.7\%$) probabilities while cutting expected total match goals ($3.84$ to $3.03$) relative to an equally strong attack-tilted Paraguay. (\textit{D}) Empirical non-loss rate, draw rate, and mean total match goals across 4,035 real competitive underdog fixtures ($1950\text{--}2026$, $Q_{\text{fav}} - Q_{\text{und}} \ge 1.5$) grouped by pre-match underdog tactical tilt.}
\label{fig:underdog_strategy}
\end{figure}

Figure~\ref{fig:underdog_strategy}(A) first maps neutral-venue win probability $P(\text{Win})$ against a standardized Top-10 consensus opponent $(5.0, 5.0)$ using the fitted bivariate Dixon--Coles model (Table~\ref{tab:2elood_params}), overlaying 13 historical squads directly onto the probability contours. The $P(\text{Win}) = 0.50$ iso-probability contour slopes gently across the grid and bends slightly at extreme offensive ratings, reflecting the non-linear bivariate Poisson mapping from log scoring intensities to discrete match outcomes. Elite balanced or attacking squads such as Hungary 1954, Germany 2014, Brazil 1970, Brazil 1982, and Spain 2010 sit comfortably above the $0.55\text{--}0.70$ neutral win-probability bands against a contemporary Top-10 peer, whereas well-known defensive overachievers such as Italy 1982, Greece 2004, Morocco 2022, Paraguay 2010, and Paraguay 2026 sit well below the $0.45$ neutral win band despite solid defensive ratings, consistent with tournament runs built on goal suppression, narrow wins, and knockout resilience.

Figure~\ref{fig:underdog_strategy}(B) and the top panel of Table~\ref{tab:underdog_strategy_theory} isolate the pure effect of tactical specialization when a heavy underdog with fixed combined strength $Q_{\text{und}} = 3.5$ faces an elite opponent with fixed strength $Q_{\text{fav}} = 6.5$ on neutral ground. Varying the underdog's specialization $\Delta_{\text{und}} \in [-1.2, +1.2]$ (setting $\text{Index}_{\text{Off}} = Q_{\text{und}} + \Delta_{\text{und}}$ and $\text{Index}_{\text{Def}} = Q_{\text{und}} - \Delta_{\text{und}}$ so total rating $Q_{\text{und}}$ stays fixed) against the favorite's specialization $\Delta_{\text{fav}}$ yields a monotonic advantage for defensive low-block specialization. Against a balanced favorite ($\Delta_{\text{fav}} = 0.0$), shifting from an open attacking posture ($\Delta_{\text{und}} = +1.0$) to a disciplined low-block ($\Delta_{\text{und}} = -1.0$) raises the underdog's non-loss probability $P(\text{Win}) + P(\text{Draw})$ more than fivefold, from $1.13\%$ to $6.12\%$ (with draw probability jumping from $0.89\%$ to $5.08\%$ and win probability rising more than fourfold from $0.24\%$ to $1.04\%$). Against an attacking favorite ($\Delta_{\text{fav}} = +0.8$), open shootouts are heavily punished ($0.43\%$ non-loss, $8.94$ expected total goals), whereas adopting a low-block multiplies survival probability by $7.2\times$ (to $3.12\%$, compressing expected total goals to $4.97$). The highest upset probabilities appear when a defensive underdog meets a conservative favorite ($\Delta_{\text{fav}} = -0.8$), where total match scoring drops to $3.12$ goals and underdog non-loss reaches $9.50\%$.

\begin{table*}[t]
\centering
\caption{\textbf{Holding overall strength constant, defensive specialization multiplies underdog non-loss probabilities under fitted bivariate Dixon--Coles projections.} Top panel evaluates a general heavy underdog ($Q_{\text{und}} = 3.5$) against an elite favorite ($Q_{\text{fav}} = 6.5$) on neutral ground; bottom panel evaluates exact pre-match ratings for Paraguay ($Q_{\text{PAR}} = 3.76$) facing Germany ($Q_{\text{GER}} = 4.65$, $\Delta_{\text{GER}} = +1.44$) in the 29 June 2026 FIFA World Cup knockout round while holding Paraguay's combined strength constant.}
\label{tab:underdog_strategy_theory}
\resizebox{\textwidth}{!}{%
\begin{tabular}{ll cccc c}
\toprule
\textbf{Matchup / Favorite Style} & \textbf{Underdog Tactical Profile} & \textbf{$P(\text{Win})$} & \textbf{$P(\text{Draw})$} & \textbf{$P(\text{Non-Loss})$} & \textbf{Exp.\ Total Goals} & \textbf{Gain vs.\ Open} \\
\midrule
\multirow{3}{*}{Defensive Favorite ($\Delta_{\text{fav}} = -0.8$)} & Low-Block Underdog ($\Delta_{\text{und}} = -1.0$) & 1.41\% & 8.09\% & \textbf{9.50\%} & 3.12 & $4.4\times$ \\
 & Balanced Underdog ($\Delta_{\text{und}} = 0.0$) & 0.97\% & 4.55\% & 5.53\% & 4.07 & $2.5\times$ \\
 & Open-Attack Underdog ($\Delta_{\text{und}} = +1.0$) & 0.42\% & 1.76\% & 2.18\% & 5.61 & \textit{ref.} \\
\midrule
\multirow{3}{*}{Balanced Favorite ($\Delta_{\text{fav}} = 0.0$)} & Low-Block Underdog ($\Delta_{\text{und}} = -1.0$) & 1.04\% & 5.08\% & \textbf{6.12\%} & 3.87 & $5.4\times$ \\
 & Balanced Underdog ($\Delta_{\text{und}} = 0.0$) & 0.65\% & 2.63\% & 3.28\% & 5.06 & $2.9\times$ \\
 & Open-Attack Underdog ($\Delta_{\text{und}} = +1.0$) & 0.24\% & 0.89\% & 1.13\% & 6.97 & \textit{ref.} \\
\midrule
\multirow{3}{*}{Attacking Favorite ($\Delta_{\text{fav}} = +0.8$)} & Low-Block Underdog ($\Delta_{\text{und}} = -1.0$) & 0.57\% & 2.55\% & \textbf{3.12\%} & 4.97 & $7.2\times$ \\
 & Balanced Underdog ($\Delta_{\text{und}} = 0.0$) & 0.31\% & 1.16\% & 1.47\% & 6.49 & $3.4\times$ \\
 & Open-Attack Underdog ($\Delta_{\text{und}} = +1.0$) & 0.10\% & 0.34\% & 0.43\% & 8.94 & \textit{ref.} \\
\midrule
\multirow{3}{*}{\shortstack[l]{2026 World Cup (29 June 2026)\\Germany '26 ($Q=4.65$, $\Delta=+1.44$)}} & \textbf{Actual Defensive Paraguay ($\Delta_{\text{PAR}} = -0.84$)} & \textbf{17.17\%} & \textbf{21.49\%} & \textbf{38.66\%} & \textbf{3.03} & \textbf{$1.13\times$ ($+20.6\%$ Draw)} \\
 & Counterfactual Balanced Paraguay ($\Delta_{\text{PAR}} = 0.00$) & 17.00\% & 19.69\% & 36.69\% & 3.41 & $1.07\times$ ($+10.5\%$ Draw) \\
 & Flipped Attacking Paraguay ($\Delta_{\text{PAR}} = +0.84$) & 16.38\% & 17.81\% & 34.19\% & 3.84 & \textit{ref.} \\
\bottomrule
\end{tabular}%
}
\end{table*}

The underlying statistical mechanism is variance amplification at low goal counts. In a discrete bivariate Poisson process with negative Dixon--Coles dependence ($\rho = -0.0413$, which slightly boosts $0\text{--}0$ and $1\text{--}1$ outcomes), reducing total match scoring volume concentrates probability mass on low-scoring scorelines where a single set piece or counter-attack decides the result or forces a draw (and, in knockout football, extra time and penalty shootouts). Trading defense for offense, on the other hand, inflates the number of scoring events, allowing the law of large numbers to assert the favorite's superior underlying skill.

Paraguay's upset elimination of four-time champions Germany in the Round of 32 at the 2026 FIFA World Cup (29 June 2026 in Foxborough, finishing $1\text{--}1$ before Paraguay won the penalty shootout) illustrates this knockout effect directly. Pre-match \textsf{2EloOD} ratings expose an extreme stylistic contrast across 237 active nations: Germany entered ranked 1st in the world in offense ($R_{\text{Off}} = 2{,}543.2$, $\text{Index}_{\text{Off}} = 5.37$) yet only 26th in defense ($R_{\text{Def}} = 2{,}150.2$, $\text{Index}_{\text{Def}} = 3.93$, giving $Q_{\text{GER}} = 4.65$ and an extreme attacking tilt $\Delta_{\text{GER}} = +1.44$). Paraguay entered as a heavy overall underdog ($Q_{\text{PAR}} = 3.76$) with the opposite profile: ranked 16th in the world defensively ($R_{\text{Def}} = 2{,}227.2$, $\text{Index}_{\text{Def}} = 4.18$, ten places higher than Germany in defense) yet only 52nd offensively ($R_{\text{Off}} = 1{,}923.4$, $\text{Index}_{\text{Off}} = 3.34$, defensive tilt $\Delta_{\text{PAR}} = -0.84$). Figure~\ref{fig:underdog_strategy}(C) and the bottom panel of Table~\ref{tab:underdog_strategy_theory} hold Paraguay's combined strength fixed at $Q_{\text{PAR}} = 3.76$ while sweeping its tactical tilt from its actual defensive build ($\Delta_{\text{PAR}} = -0.84$) to a flipped open-attack counterfactual ($\Delta_{\text{PAR}} = +0.84$). Against the world's top-ranked attack, Paraguay's defensive structure cut expected match scoring by $0.80$ goals ($3.84$ down to $3.03$, pulling Germany's expected scoring down from $2.59$ to $2.04$). In a knockout match where a 90-minute draw leads to penalties, that goal compression lifted Paraguay's draw probability by $20.6\%$ relative ($17.81\%$ to $21.49\%$), raised its 90-minute non-loss probability by $13.1\%$ relative ($34.19\%$ to $38.66\%$), improved its 90-minute win probability by $4.8\%$ relative ($16.38\%$ to $17.17\%$), and lifted its implied knockout advancement probability under a symmetric shootout ($P(\text{Win}) + \tfrac{1}{2}P(\text{Draw})$) by $10.4\%$ relative ($25.29\%$ to $27.92\%$). Holding Germany to a $1\text{--}1$ draw and winning on penalties played out along the exact margin identified by the model.

To check whether this theoretical expectation holds broadly across international football and is not an artifact of log-linear extrapolation or isolated upsets, I examined all $N = 4{,}035$ real competitive (non-friendly) matches played from 1950 to 2026 in which an underdog faced a substantially stronger favorite ($Q_{\text{fav}} - Q_{\text{und}} \ge 1.5$). Figure~\ref{fig:underdog_strategy}(D) groups these real fixtures by the underdog's pre-match tactical tilt into defensive underdogs ($\Delta_{\text{style}} < -0.4$, $N = 970$, mean gap $2.05$), balanced underdogs ($\lvert \Delta_{\text{style}} \rvert \le 0.4$, $N = 2{,}073$, mean gap $1.99$), and attacking underdogs ($\Delta_{\text{style}} > +0.4$, $N = 992$, mean gap $1.96$).

The counterfactuals in Panels~(B)--(C) and the observational data in Panel~(D) measure different things. Whereas the counterfactual varies tactical balance at fixed team quality $Q$, pre-match Elo tilt ($\Delta_{\text{style}}$) in the 4,035 historical fixtures is not a match-day dial that a coach can turn freely before kickoff; it reflects roster and tactical tendencies built up over prior matches, contrasting defensively constructed squads with attack-heavy ones. Even with that caveat, the match record backs the goal-compression effect while adding a practical qualification. Attacking underdogs play much higher-scoring matches, averaging $4.78$ total goals per game compared to $3.62$ for balanced underdogs and $3.30$ for defensive underdogs (an OLS regression controlling for quality gap $Q_{\text{gap}}$, home status, and neutral venue yields a slope of $+1.083$ total goals per unit of underdog attacking tilt, $t = 15.47$, $p = 1.67 \times 10^{-52}$). Open attacking underdogs also suffer the worst empirical survival outcomes, recording the lowest non-loss rate ($12.30\%$) and lowest draw rate ($8.27\%$), trailing both defensive underdogs ($13.81\%$ non-loss, $10.21\%$ draw, despite facing a larger mean rating gap) and balanced underdogs ($15.24\%$ non-loss, $11.05\%$ draw; controlled logistic regression shows a negative draw slope on attacking tilt of $-0.177$, $p = 0.072$). The slight edge of balanced underdogs over extreme defensive underdogs in real fixtures ($15.24\%$ vs.\ $13.81\%$) points to a practical floor on attacking ability: squads whose extreme negative tilt reflects structural inability to counter-attack rarely recover once the favorite scores first. Defensively oriented underdogs survive at higher rates than open attacking ones provided they retain sufficient counter-attacking threat, a balance seen in effective tournament runs such as Greece 2004, Paraguay 2010, Morocco 2022, and Paraguay 2026.

\FloatBarrier
\section{Conclusions} \label{Sec4}

This paper introduced a two-dimensional offensive--defensive Elo model (\textsf{2EloOD}) for historical and tactical analysis of international football, applied across 49,520 matches from 1872 to 2026. Separating attacking output from defensive solidity via symmetric, zero-sum goal-residual updates, capped goal-margin scaling, and causal annual home-advantage adaptation yields a lightweight rating system for tracking how national teams play and win across eras.

The main empirical result is a multi-level confirmation of the 1982 turning point in international football. Italy's pre-match defensive skew against Brazil at Sarri\`a ($\Delta_{\text{ITA}} = -1.24$) lowered expected match scoring by more than a full goal and raised its upset odds at fixed overall strength. Over the next 28 years, FIFA World Cup champions shifted from the attacking pattern of 1950--1978 into the defensive control era of 1982--2010 ($p = 0.040$), while paired comparisons across all 20 finals show that defensive strength separates winners from runners-up ($p = 0.047$). Across the wider World Top-20, teams became significantly more defensive after 1982 ($p = 2.4 \times 10^{-4}$ vs.\ 1966--1981), hit their lowest point at Italia '90, and returned to their 1966--1981 balance only after 2011--2014 ($p < 10^{-4}$ vs.\ 1982--2010; $p = 0.128$ vs.\ 1966--1981). Comparing Brazil's \textsf{2EloOD} record with S\'ocrates and Zico's accounts separates absolute from relative change: Brazil tightened sharply in absolute defensive terms right after 1982 ($p = 0.013$ in goals conceded; $p = 0.0037$ in raw tilt), yet because rival elite nations shifted even further toward defense, Brazil's deepest peer-relative defensive period arrived later in 2011--2026 just as the rest of world football moved back toward attack.

One open question raised by the 2011--2014 international rebound is what drove elite football back from defensive containment toward proactive attacking play. Many football historians and analysts point to the positional-play revolution led by Pep Guardiola from 2008 onward, which drew on Johan Cruyff's 1974 Netherlands and Tel\^e Santana's 1982 Brazil (\textit{futebol bonito}), as a likely catalyst for the return to attacking play \citep{Wilson2018, Cox2019}. Yet national-team fixtures alone cannot isolate that mechanism directly, because tactical ideas usually originate and spread first through elite club football, where coaches work with players daily across dense weekly domestic and continental calendars before those principles filter unevenly into international squads. Testing whether the Guardiola era drove a wider return to attacking play therefore requires extending \textsf{2EloOD} to longitudinal club Elo datasets, building on recent studies showing the effectiveness of Elo-based rating formulas in European club competitions \citep{Csato2024c, CsurillaCsato2026}. Such an extension must account for structural differences absent from international football, including transfer-driven roster turnover, wide financial gaps and squad market valuations across clubs and leagues \citep{CsurillaCsato2026}, seasonal promotion and relegation, higher match frequencies that alter appropriate learning rates, and club-specific home-advantage dynamics.

Normalizing offensive and defensive ratings against contemporary Top-10 peers also captures enduring national profiles (such as Italy's defensive identity and Germany's attacking tilt), separates distinct tactical periods within single federations (such as Spain across 2008--2026), and quantifies the underdog effect. Combining the bivariate Dixon--Coles probability surface, Paraguay's 2026 World Cup shootout elimination of top-attacking Germany ($+20.6\%$ relative draw boost from goal compression), and 4,035 real competitive underdog matches demonstrates that compact defensive organization lowers expected goal volume ($p < 10^{-51}$) and raises survival chances against stronger opponents, provided the underdog retains enough counter-attacking threat to stay dangerous. Because \textsf{2EloOD} requires only match scorelines, dates, venues, and tournament tiers, and updates ratings in $O(1)$ closed-form steps without iterative global state-space re-estimation, it stays transparent, easy to audit, and numerically stable across sparse match networks spanning historical eras, youth and women's international competitions, and lower-tier domestic leagues where optical tracking and event-stream data are unavailable. Future work can extend this representation to club-level tactical diffusion studies, integrate expected goals (xG) into the goal-residual update equations where shot-level data exist, and apply the tactical tilt surface to live in-game win-probability, knockout strategy, and expanded World Cup tournament format simulations where realistic stylistic matchups shape competitive balance \citep{Csato2021a, Renno-Costa2023, DevriesereCsatoGoossens2025, Renno-Costa2026}. All code and reproducible scripts are publicly available at \url{https://github.com/cesarrennocosta/multiElo}.

\section*{Acknowledgements}
\addcontentsline{toc}{section}{Acknowledgements}

The author thanks L\'aszl\'o Csat\'o for relevant discussions. This work was supported by the Coordena\c{c}\~ao de Aperfei\c{c}oamento de Pessoal de N\'ivel Superior (CAPES) -- Finance Code 001, the Conselho Nacional de Desenvolvimento Cient\'ifico e Tecnol\'ogico (CNPq), and the Universidade Federal do Rio Grande do Norte (UFRN) via the Pr\'o-Reitoria de Pesquisa (PROPESQ) and the Instituto Metr\'opole Digital (IMD). Computational resources were provided by the High-Performance Computing Center of UFRN (N\'ucleo de Processamento de Alto Desempenho -- NPAD/UFRN).

\bibliographystyle{apalike}
\bibliography{All_references}

\end{document}